\documentclass[twocolumn]{aastex63}

\usepackage{lineno}
\usepackage{CJKutf8}
\submitjournal{ApJ}

\shorttitle{BHB Calibration}
\shortauthors{Cao et al.}

\usepackage{natbib}

\defcitealias{kinman_etal_00}{K00}
\defcitealias{behr_03_hs}{B03}

\begin{document}

\title{Absolute Magnitude Calibration of Blue Horizontal Branch Stars}

\author[0000-0001-6655-854X]{Chengye Cao}
\affiliation{Department of Astronomy, School of Physics and Astronomy, Shanghai Jiaotong University,\\ 800 Dongchuan Road, Shanghai 200240, People’s Republic of China}
\affiliation{State Key Laboratory of Dark Matter Physics, School of Physics and Astronomy, Shanghai Jiaotong University, Shanghai 200240, People’s Republic of China}
\affiliation{Key Laboratory for Particle Astrophysics and Cosmology (MOE) / Shanghai Key Laboratory for Particle Physics and Cosmology, Shanghai 200240, People’s Republic of China}

\author[0000-0001-5017-7021]{Zhao-Yu Li}
\affiliation{Department of Astronomy, School of Physics and Astronomy, Shanghai Jiaotong University,\\ 800 Dongchuan Road, Shanghai 200240, People’s Republic of China}
\affiliation{State Key Laboratory of Dark Matter Physics, School of Physics and Astronomy, Shanghai Jiaotong University, Shanghai 200240, People’s Republic of China}
\affiliation{Key Laboratory for Particle Astrophysics and Cosmology (MOE) / Shanghai Key Laboratory for Particle Physics and Cosmology, Shanghai 200240, People’s Republic of China}

\author[0000-0002-7662-5475]{João A. S. Amarante}
\affiliation{Department of Astronomy, School of Physics and Astronomy, Shanghai Jiaotong University,\\ 800 Dongchuan Road, Shanghai 200240, People’s Republic of China}
\affiliation{State Key Laboratory of Dark Matter Physics, School of Physics and Astronomy, Shanghai Jiaotong University, Shanghai 200240, People’s Republic of China}
\affiliation{Key Laboratory for Particle Astrophysics and Cosmology (MOE) / Shanghai Key Laboratory for Particle Physics and Cosmology, Shanghai 200240, People’s Republic of China}

\author[0000-0003-3250-2876]{Yang Huang}
\affiliation{School of Astronomy and Space Science, University of Chinese Academy of Sciences, Beijing 100049, People’s Republic of China}
\affiliation{National Astronomical Observatories, Chinese Academy of Sciences, Beijing, People’s Republic of China}

\author[0000-0002-0642-5689]{Xiang-Xiang Xue}
\affiliation{CAS Key Laboratory of Optical Astronomy, National Astronomical Observatories, Chinese Academy of Sciences, Beijing 100101, People's Republic of China}
\affiliation{Institute for Frontiers in Astronomy and Astrophysics, Beijing Normal University, Beijing 102206, People’s Republic of China}



\correspondingauthor{Zhao-Yu Li}
\email{lizy.astro@sjtu.edu.cn}

\correspondingauthor{João A. S. Amarante}



\begin{abstract}
Blue horizontal branch (BHB) stars are luminous standard candles that trace the Galactic halo to great distances, but how their luminosity varies with $\rm{[Fe/H]}$ has remained unsettled, limiting distance precision to 5--10 percent when only color index is used. Utilizing 889 BHBs in 17 high-latitude globular clusters, we detect a metallicity dependence of the Gaia $G$-band absolute magnitude of $\mathrm{0.13\pm0.01}$ mag per dex in [Fe/H], and derive a new empirical calibration as a function of $(BP-RP)_0$ and [Fe/H]. An astrometry-based luminosity fit to a 582-member LAMOST field BHB sample with DESI-calibrated metallicities recovers a consistent metallicity dependence and an absolute magnitude zero-point that agrees within 2\%. Validation against 28 high-resolution spectroscopic BHBs demonstrates that the metallicity-induced bias of the previous calibration is alleviated. To extend the calibration beyond $\mathrm{[Fe/H]} =-1$, we also propose a Paschen-line profile diagnostic method to search for metal-rich BHBs in the Gaia RVS spectra. Our work represents a crucial step toward establishing BHBs as well-calibrated distance indicators.

\end{abstract}



\section{Introduction} \label{sec:intro}

Blue horizontal branch stars (BHBs) are helium-burning giants\footnote{To clarify the terminology used in this work, the BHBs refer to A-type BHBs with effective temperature between the RR Lyrae instability strip ($\sim$ 7400 K) and the ``Grundahl-jump" ($\sim$ 11500 K) \citep{grundahl_etal_99}.} with relatively small variation of luminosity with temperature,  making them ideal ``standard candles" to study the old population of the Milky Way halo to great distances \citep[e.g.,][]{greenstein_etal_74,beers_etal_92,santucci_etal_15,thomas_etal_18,amarante_etal_24}. The luminosity of BHB stars primarily depends on color index (or effective temperature $T_{\rm{eff}}$) and iron abundance ($\rm{[Fe/H]}$, or metallicity). Although the color dependence can be easily visualized in globular clusters (GCs), the existence of metallicity dependence is debated. \cite{deason_etal_11} did not find any obvious trend of BHB luminosity with [Fe/H] in 10 globular clusters with SDSS DR8 photometry. The absolute magnitude spread around the BHB color-magnitude sequence suggests a statistical distance error of 5\%. Their equation has been widely adopted in photometric studies of BHBs and modified for use in other bands \citep{belokurov_16,cetus_bhb_22}. Several works have demonstrated that including metallicity information provides little improvement in the statistical error of BHB distance estimation \citep{santucci_etal_15b,utkin_dambis_20,barbosa_etal_22,ju_etal_26}. On the other hand, utilizing the statistical parallax method of \cite{sba_12}, \cite{fs_13} found that the equation given by \cite{deason_etal_11} systematically underestimates the field BHB distance for more metal-poor stars, supporting the existence of the metallicity dependence of BHB luminosity. \cite{hu_etal_25} constrained the linear metallicity dependence term at $\rm{0.23\,mag\,dex^{-1}}$ for globular cluster BHBs but did not verify their equation in field BHBs.

Despite the growing size of the field BHB sample in the era of large spectroscopic surveys \citep{xue_08,santucci_etal_15b,ju_etal_24,desi_bhb,wang_etal_26}, detecting and characterizing the metallicity dependence of BHB luminosity remains challenging for the following reasons. Firstly, metal-related absorption lines in the hot star spectra are relatively weak for iron abundance determination. Spectroscopy pipelines specifically optimized for hot stars are also very lacking \citep{xiang_etal_22,sun_25,ju_etal_25,mou_etal_26}. The number of BHB stars with homogeneous high-resolution spectroscopy (HRS) characterization is fewer than 50 \citep{kinman_etal_00,behr_03_hs}, which makes it challenging to calibrate the $\rm{[Fe/H]}$ measurements in low-resolution spectra.

In the pre-Gaia era, the absolute magnitude zero-point of the BHB luminosity was anchored by RR Lyrae stars \citep{wilhelm_etal_99,clewley_etal_02} or globular clusters \citep{hayes_79,preston_etal_91,brown_etal_08} or theoretical models \citep{sirko_etal_04}, but very few of them were directly constrained by the observations of field BHBs. Using Hipparcos parallaxes of 11 nearby BHBs, \cite{altmann_00} derived $M_{\rm{V}}=0.63\pm 0.08$ mag for $\rm{[Fe/H]} \sim -1.5 \,dex,(B-V)_0\sim 0.2\,mag$. By that time, the parallax error was too large to detect a metallicity dependence in BHB luminosity. Now, with precise Gaia parallaxes \citep{gaia_dr3}, we demonstrate that calibrating the zero-point of BHB luminosity incorporating metallicity dependence becomes feasible.

In this work, we utilize two independent approaches to calibrate the absolute magnitudes for BHB stars. In Sections \ref{subsec:gc_bhb} and \ref{subsec:abl}, we describe the BHB selection in high-latitude globular clusters and a low-resolution spectroscopic catalog for field BHBs from the LAMOST survey, respectively. The calibration of absolute Gaia $ G$- band magnitude against color index $(BP-RP)_0$ (or effective temperature $T_{\rm{eff}}$) and metallicity ([Fe/H]) is derived in Section \ref{sec:resu}. We discuss several key technical aspects of our calibration in Section \ref{sec:discu} and conclude in Section \ref{sec:conclu}.

\section{Sample \& Methods} \label{sec:meth}

We utilized a hybrid strategy to study the [Fe/H] dependence of BHB luminosity. BHBs from both globular clusters and the MW halo field are utilized to derive the calibration formula in a mutually independent manner. To provide external validation, we also compile a high-resolution spectroscopic BHB sample to evaluate the performance of the two equations. 

\subsection{Globular Cluster Sample} \label{subsec:gc_bhb} 

Globular clusters are good calibrators because their canonical metallicities are well-measured and the BHBs therein share the same value of age and metallicity \citep{behr_03,schaeuble_etal_15}. The appropriate functional form of the calibration equation at a given [Fe/H] can be well constrained by the color-magnitude sequence of globular cluster BHBs. 

Utilizing globular clusters for BHB calibration has advantages and disadvantages. On the one hand, the separation between the BHB and blue straggler (hereafter named BS) is very clean due to the significant difference in absolute magnitude. The systematic (zero-point bias of Gaia parallax) and statistical uncertainties have a negligible impact because all GC members are situated at the same distance. With BHB being the immediate progeny of RGB tip stars, we can assign $\rm{[Fe/H]}$ based on precise measurements on red giant stars in the same cluster. On the other hand, the photometric quality is compromised in the crowded star field of globular clusters. Specific quality cuts are needed to alleviate this issue. Since the [Fe/H] range of globular clusters does not fully span the [Fe/H] distribution of field BHBs, complementary calibration using field BHBs is also needed.


We utilize the globular clusters that follow the following criteria: absolute Galactic latitude $|b|>20^{\circ}$ to minimize the field star contamination, and line-of-sight reddening $E(B-V)<0.1$ to minimize the impact of the choice of extinction map and the variation of the extinction law. As illustrated by Fig. 7 of \cite{gc_dist_edr3}, clusters with $E(B-V)<0.1$ have a distance uncertainty smaller than 4\%, making them suitable calibrators. To ensure representative [Fe/H] coverage at the metal-rich end, we add one additional cluster with $\rm{|b|= 18^{\circ}\,\& \,E(B-V)=0.06}$, NGC 6362 ($\rm{[Fe/H]=-0.99}$). The above cut results in 18 clusters.

To robustly identify GC member stars with good photometry, we first select high-confidence cluster member stars (membership probability higher than 0.9) from the globular cluster star catalog of \cite{gc_catalog} that meet the following criterion: \texttt{ruwe}$<$1.4,  \texttt{astrometric\_excess\_noise}$<$0.2 and a corrected \texttt{phot\_bp\_rp\_excess\_factor} between -0.14 and 0.14 \citep[Following table 2 of][]{riello_etal_21}. To alleviate the crowded field issue, we remove stars with \texttt{ipd\_frac\_multi\_peak}$>$3.

\begin{figure*}[ht]
    \centering
    \includegraphics[width=\textwidth]{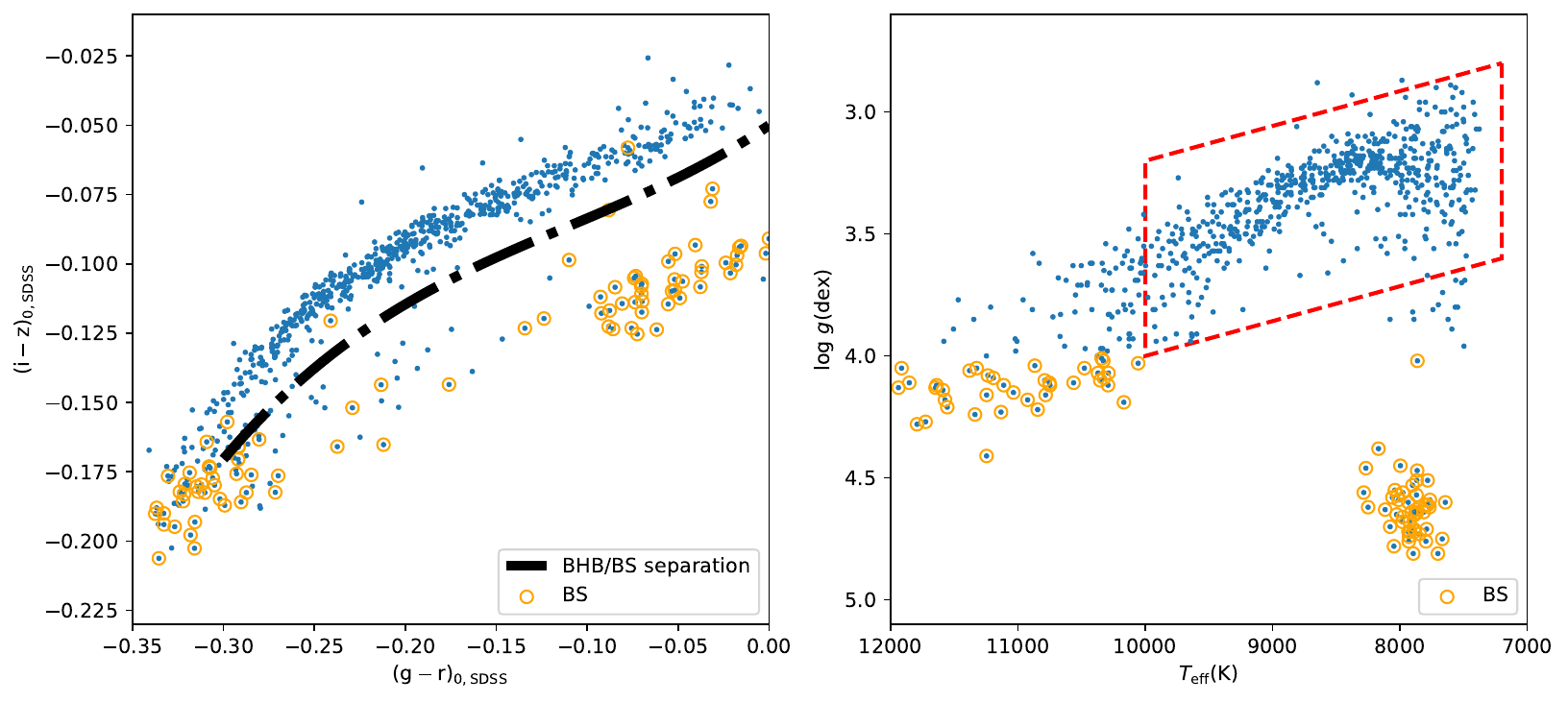}
    \caption{Illustration of the spectroscopic and photometric BHB selections. BHB candidates (shown as blue points) are selected from the catalog of \cite{ju_etal_24} with a spectral signal-to-noise ratio cut at 100 and cross-matched against the Gaia synthetic photometry catalog. Empty orange circles in both panels represent blue straggler (BS) contaminants with $\log g>4.0\,\mathrm{dex}$. Left panel: Distribution of the candidates in the $\mathrm{(g-r)}_{0,\mathrm{SDSS}}-\mathrm{(i-z)}_{0,\mathrm{SDSS}}$ color-color space. The black dotted-dashed line is used to separate BHB from BS contaminants in globular clusters. Right panel: Distribution of the candidates in the $T_{\mathrm{eff}}$--$\log g$ plane. The parallelogram region enclosed by the red dashed lines is defined as the region of BHB.}
    \label{fig:sel_bhb}
\end{figure*}

Then, we select BHB member stars from the Gaia Synthetic Photometry Catalogue \citep[GSPC,][]{gdr3_gspc} by imposing the following criteria: $\mathrm{(g-r)_{0,SDSS}\in [-0.3,0.0],(i-z)_{0,SDSS}\in [-0.2,0.0]}$. The use of $\rm{z-}$band photometry around the Paschen break has been used as a surface-gravity indicator for BHB selection \citep{vickers_etal_12,belokurov_16,deason_18,amarante_etal_24}. Here, the boundary between BHB and BS contaminants is illustrated by the left panel of Figure \ref{fig:sel_bhb}:

\begin{equation}
    (i-z)=4.57(g-r)^3+1.50(g-r)^2+0.44(g-r)-0.05
    \label{eq:0}
\end{equation} 

Where BHB and BS occupy the upper and lower color-color sequences, respectively. To showcase the effectiveness of this BHB selection strategy, we crossmatch our LAMOST BHB sample against the GSPC catalog and display the corresponding color-color diagram in the left panel of Figure \ref{fig:sel_bhb}. The majority of the BS contaminants (marked by empty orange circles) is below the BHB/BS boundary defined by Equation \ref{eq:0}, which is consistent with the expectation from previous works \citep{Li_etal_19,yu_etal_24}. The Gaia DR3 RR Lyrae stars are also removed \citep{gdr3_rrl}. We also require $\mathrm{(r-i)_{0,SDSS}<0.57 (g-r)_{0,SDSS}}$ to exclude quasar contaminants. After iteratively removing 3-sigma outliers from a second-order polynomial fit in the $M_G-(BP-RP)_0$ plane for each cluster, we obtain the final 889 BHBs in 17 clusters to perform the calibration. One cluster, NGC 1261, is discarded because the number of BHBs that satisfy the above criteria is below 10. We adopt the $\rm{[Fe/H]}$ values from \cite{harris_10} and distance estimates from \cite{gc_dist_edr3}. $E(B-V)$ values are taken from \cite{sfd_98}. Detailed properties of the selected globular clusters are presented in Table \ref{tab:gc_bhb}.

\begin{deluxetable*}{cccccccc}
\tablenum{1}
\tablecaption{Properties of the globular clusters (GC) selected in Section \ref{subsec:gc_bhb}. $l$ and $b$ are the Galactic coordinates of the GC center.\label{tab:gc_bhb}}
\tablewidth{0pt}
\decimalcolnumbers
\tablehead{
\colhead{NGC} &
\colhead{$l$ (deg)} &
\colhead{$b$ (deg)} &
\colhead{Dist (pc)\textsuperscript{a}} &
\colhead{$E(B-V)$ (mag)\textsuperscript{b}} &
\colhead{$N_{\rm BHB}$}\textsuperscript{c} &
\colhead{$M_{G,GC}$}\textsuperscript{d} &
\colhead{$\rm{[Fe/H]}$}\textsuperscript{e} \\
}
\startdata
288 & 152.30 & $-89.38$ & 8990 & 0.011 & 49 & 0.745 $\pm$ 0.013 & $-1.32$ \\
1851 & 244.51 & $-35.03$ & 11950 & 0.033 & 19 & 0.755 $\pm$ 0.024 & $-1.18$ \\
1904 & 227.23 & $-29.35$ & 13080 & 0.027 & 26 & 0.668 $\pm$ 0.019 & $-1.60$ \\
4590 & 299.63 & $36.05$ & 10400 & 0.054 & 30 & 0.655 $\pm$ 0.011 & $-2.23$ \\
5024 & 332.96 & $79.76$ & 18500 & 0.018 & 136 & 0.678 $\pm$ 0.005 & $-2.10$ \\
5053 & 335.70 & $78.95$ & 17540 & 0.015 & 33 & 0.586 $\pm$ 0.013 & $-2.27$ \\
5272 & 42.22 & $78.71$ & 10180 & 0.012 & 60 & 0.720 $\pm$ 0.017 & $-1.50$ \\
5466 & 42.15 & $73.59$ & 16120 & 0.015 & 58 & 0.618 $\pm$ 0.005 & $-1.98$ \\
5904 & 3.86 & $46.80$ & 7480 & 0.033 & 64 & 0.743 $\pm$ 0.017 & $-1.29$ \\
6205 & 59.01 & $40.91$ & 7420 & 0.015 & 83 & 0.739 $\pm$ 0.014 & $-1.53$ \\
6341 & 68.34 & $34.86$ & 8500 & 0.019 & 51 & 0.663 $\pm$ 0.012 & $-2.31$ \\
6362 & 325.09 & $-17.95$ & 7650 & 0.060 & 19 & 0.868 $\pm$ 0.018 & $-0.99$ \\
6752 & 336.49 & $-25.63$ & 4130 & 0.049 & 45 & 0.669 $\pm$ 0.021 & $-1.54$ \\
6981 & 35.16 & $-32.68$ & 16660 & 0.050 & 15 & 0.724 $\pm$ 0.034 & $-1.42$ \\
7078 & 65.01 & $-27.31$ & 10710 & 0.096 & 61 & 0.686 $\pm$ 0.013 & $-2.37$ \\
7089 & 53.37 & $-35.77$ & 11690 & 0.039 & 71 & 0.740 $\pm$ 0.012 & $-1.65$ \\
7099 & 27.18 & $-46.84$ & 8460 & 0.044 & 69 & 0.574 $\pm$ 0.012 & $-2.27$ \\
\enddata
\tablecomments{\textsuperscript{a}: Heliocentric distance from \cite{gc_dist_edr3}. \textsuperscript{b}: Extinction values from the 2D dist map of  \cite{sfd_98}, divided by a correction factor of 1.14 in accordance with \cite{yuan_xiang_13}. \textsuperscript{c}: Number of BHBs that pass the selection criteria. \textsuperscript{d}: The fitted absolute magnitude of BHBs at $(BP-RP)_0= 0.1$ and its error (without accounting for the statistical error of GC distance). \textsuperscript{e}: $\rm{[Fe/H]}$ given by the updated GC catalog of \cite{harris_10}. The latest 2010 version of the catalog can be found here: \url{https://physics.mcmaster.ca/~harris/mwgc.dat}.}
\end{deluxetable*}

\begin{figure*}[ht]
    \centering
    \includegraphics[width=\textwidth]{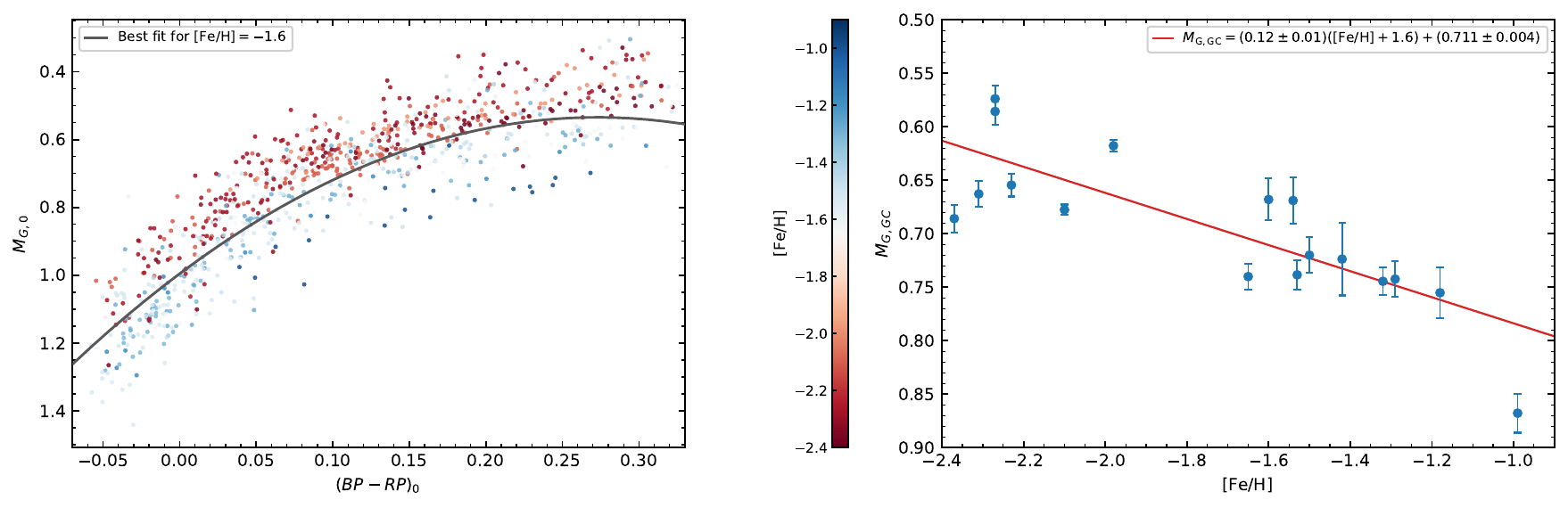}
    \caption{Left panel: The distribution of GC BHBs in the $(BP-RP)_0-M_{G,0}$ diagram. The solid curve represents the best-fitting BHB sequence given by Equation~\ref{eq:1} at $\mathrm{[Fe/H]} = -1.6$. Right panel: Correlation between the absolute magnitude of the BHB sequence at $(BP-RP)_0 = 0.1$ ($M_{G,\mathrm{GC}}$) and the metallicity of the host GC, $\mathrm{[Fe/H]}$. The solid red line shows the best-fitting linear relation.}
    \label{fig:gc_bhb_cmd}
\end{figure*}

The distribution of GC BHBs in the $\rm{(BP-RP)_0-M_{G,0}}$ diagram is illustrated in the left panel of Figure \ref{fig:gc_bhb_cmd}. To better visualize the metallicity dependence of BHB luminosity, we fit the BHB color-magnitude sequence of each GC with a second-order polynomial to constrain its position at color index $(BP-RP)_0=0.1$, which we name $M_{G,GC}$. The correlation between [Fe/H] and $M_{G,GC}$ is shown in the right panel of Figure \ref{fig:gc_bhb_cmd} and fitted with a linear equation as follows: 

\begin{equation}
    \rm{M_{G,GC}=(0.12\pm 0.01)([Fe/H]+1.6)+(0.71\pm 0.004)}
    \label{eq:mg_gc}
\end{equation} 

\subsection{Field BHB Sample} \label{subsec:abl}

The sub-sample for field BHB calibration is selected from the BHB parameter catalog of \cite{ju_etal_25} as follows. We begin by excluding 42 sources without Gaia astrometry within a crossmatch radius of 3 arcseconds and 237 RR Lyrae stars \citep{gdr3_rrl}. To perform BHB/BS separation, we define real BHBs as those that fall within the parallelogram region in the $T_{\rm{eff}}-{\rm{log}}\,g$ space as depicted by the red dashed lines in the right panel of Figure \ref{fig:sel_bhb}. BHBs with $T_{\rm{eff}}>10^4K\,\&\log g<4\,\rm{dex}$ are not used for calibration, for reasons we will explain in Section \ref{subsec:comp}. To justify this operation, we select stars with ${\rm{log}}\,g>4.0\,\rm{dex}$ and cross-match them with the Gaia Synthetic Photometry Catalogue \citep{gdr3_gspc}. As demonstrated by the left panel of Figure \ref{fig:sel_bhb}, these stars (marked by empty orange circles) occupy the BS sequence in the $\mathrm{(g-r)_{0,SDSS}-(i-z)_{0,SDSS}}$ color space. Subsequently, sources with $\rm{[Fe/H]>-1}$ or spectral signal-to-noise ratio lower than 100 are excluded. $\rm{[Fe/H]=-1}$ is often used as the boundary to separate BHB, but we will show evidence of BHB candidates with $\rm{[Fe/H]>-1}$ in Section \ref{subsec:rich}. Nevertheless, we still impose this conservative cut to match the $\rm{[Fe/H]}$ range of the GC BHB sample. 582 BHBs remain after a final cut of \texttt{ruwe}$<$1.4, \texttt{phot\_bp\_rp\_excess\_factor}$<$1.5, and \texttt{astrometric\_excess\_noise}$<$0.25. The mean random error of the parallax is 0.02 mas. 67\% of the final sample has relative parallax uncertainty better than 10\%, and only 1 star has a negative parallax. Because all BHBs are located at Galactic latitudes greater than 20 degrees, 89\% of them have an extinction value smaller than 0.1 according to \cite{sfd_98}.

\begin{figure*}[ht]
    \centering
    \includegraphics[width=\textwidth]{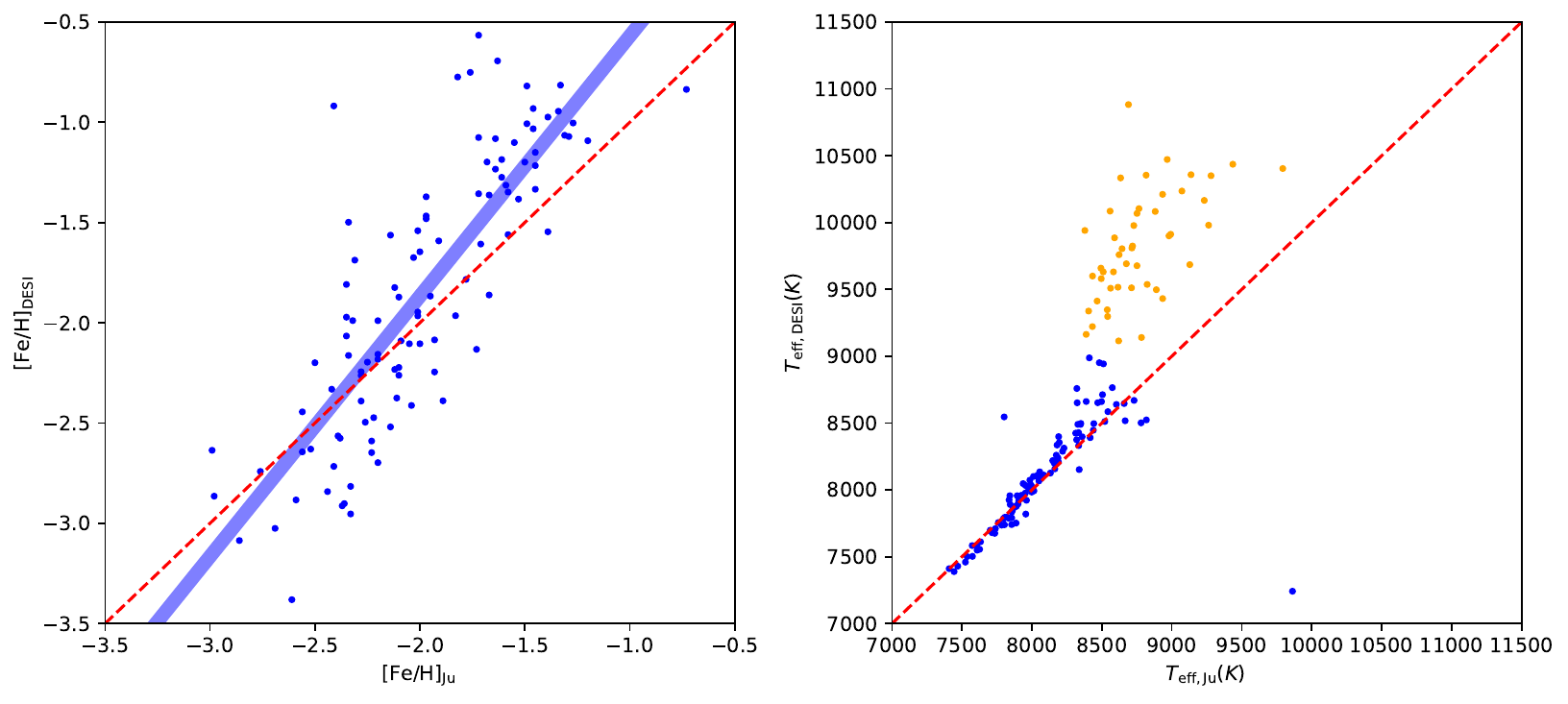}
    \caption{Comparison of spectroscopic measurements between DESI and LAMOST, for 154 BHBs observed by both surveys, with $\rm{[Fe/H]}$ and $T_{\rm{eff}}$ in the left and right panels, respectively. Orange and blue points are divided by $T_{\rm{eff,DESI}}=9000K$. Only BHBs with $T_{\rm{eff}}<9000K$ are included in the $\rm{[Fe/H]}$ comparison, which is fitted with a linear relation. As shown in the right panel, the deviation from the 1:1 $T_{\rm{eff}}$ agreement (delineated by the red dashed lines) becomes much larger beyond 9000 K.}
    \label{fig:ju_desi}
\end{figure*}

We also recalibrate the $\rm{[Fe/H]}$ measurement onto the scale of the DESI DR1 MWS catalog \citep{desi_dr1}. This treatment stems from the practical consideration that the DESI survey covers BHB halo stars to a much further distance range than LAMOST, where our calibration equation provides a more reliable distance estimate than Gaia parallax. To assemble a larger sample from the cross-match between DESI and LAMOST, we apply the same BHB selection criteria as in the previous paragraph but relax the signal-to-noise ratio threshold to 50 and keep only the DESI measurement with $\rm{RVS\_WARN==0}$, $\rm{FEH\_ERR<0.15}$, and $\rm{FE\_H\in(-3.5,-0.5)}$. The comparison between the two spectroscopic measurements for 154 common BHBs (which we name as the DESI-LAMOST sample) is shown in Figure \ref{fig:ju_desi}. The $T_{\rm{eff}}$ values nicely follow the 1:1 relation below 9000 K, but the DESI catalog gives significantly higher $T_{\rm{eff}}$ for the hottest BHBs. To ensure the internal consistency of the color-temperature relation, we restrict the recalibration to BHBs cooler than 9000 K. For these cool BHBs, the $\rm{[Fe/H]}$ comparison exhibits a slightly steeper slope than the 1:1 relation. This is probably because \cite{ju_etal_25} used model spectra with fixed $\rm{[\alpha/Fe]}$ to train their Stellar Label Machine \citep[SLAM,][]{slam_20}, whereas $\rm{[\alpha/Fe]}$ is variable in the DESI \texttt{RVSpecFit} pipeline. In the low-resolution spectra of BHBs, the $\rm{[Fe/H]}$ information mainly comes from the equivalent width of the Ca II K absorption lines. Since MW halo stars follow a linear relation between $\rm{[Ca/Fe]}$ and $\rm{[Fe/H]}$, the resulting [Fe/H] estimates are therefore affected by [Ca/H], which might be the cause of this systematic deviation. The best-fit equation for the $\rm{[Fe/H]}$ recalibration is as follows:

\begin{equation}
     \rm{[Fe/H]_{DESI}}+1.6= (1.30\pm 0.09)\times (\rm{[Fe/H]_{Ju}}+1.6)+(0.25\pm0.05)
    \label{eq:feh}
\end{equation} 

\begin{figure}
    \centering
    \includegraphics[width=\linewidth]{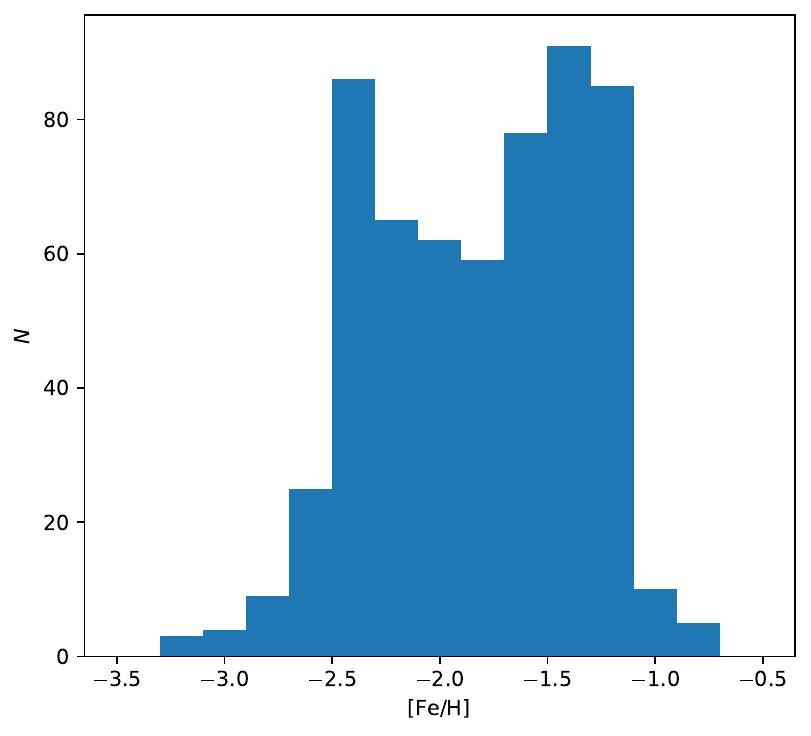}
    \caption{The [Fe/H] distribution (after the DESI-based recalibration) of the 582 LAMOST field BHB sample \citep{ju_etal_25} used for the astrometry-based luminosity fit in Section \ref{subsec:abl}.}
    \label{fig:ju_mdf}
\end{figure}

The $\rm{[Fe/H]}$ distribution function of the final sample after recalibration is shown in Figure \ref{fig:ju_mdf}. 22\% of the sample has $\rm{[Fe/H]<-2.3}$, the lower limit of globular clusters. A deficit of BHB stars near the metal-rich edge of $\rm{[Fe/H]=-1}$ is observed, which is partially caused by a cut in the equivalent width of Ca II K absorption lines (a proxy for [Fe/H]) during the preliminary BHB candidate selection of \cite{ju_etal_24}. 

\subsection{HRS Sample: KB03}

\begin{figure}
    \centering
    \includegraphics[width=\linewidth]{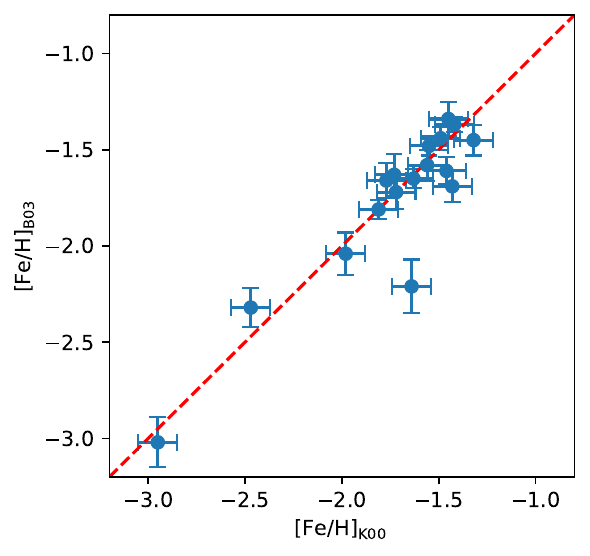}
    \caption{The comparison between [Fe/H] measured by \citetalias{kinman_etal_00} and \citetalias{behr_03_hs} for 17 BHBs in common with errorbars.}
    \label{fig:feh_check}
\end{figure}

We complement the above calibration with a high-resolution spectroscopic BHB sample from \cite{kinman_etal_00} and \cite{behr_03_hs} (hereafter referred to as \citetalias{kinman_etal_00} and \citetalias{behr_03_hs}). With heliocentric distance being smaller than 1 kpc, BHBs compiled in these two papers have a median relative parallax error of 1.2\%. The extinction $E(B-V)$ is taken from the corresponding literature. \footnote{Although there are other high-resolution spectroscopic studies on nearby BHB \citep{adelman_hill_87,adelman_etal_96,for_sneden_10,kafando_etal_16}, we chose not to include them in our calibration mainly because they are all covered by K00 and B03, and the sample size is smaller.}

Although \citetalias{behr_03_hs} did not optimize their data reduction procedure for abundance determination, their $\rm{[Fe/H]}$ measurements exhibit good consistency with those of \citetalias{kinman_etal_00} among common stars as demonstrated by Figure \ref{fig:feh_check}. Since \citetalias{kinman_etal_00} did not provide the statistical error of $\rm{[Fe/H]}$ for individual stars, we assume a universal value of 0.1 dex. This value is determined so that the uncertainty-normalized $\rm{[Fe/H]}$ difference between \citetalias{kinman_etal_00} and \citetalias{behr_03_hs} has a standard deviation of 1. The only exception is HD 180903. The discrepancy in $T_{\rm{eff}}$ and [Fe/H] is 300 K and 0.3 dex, respectively. To determine which measurement to adopt, we utilize VOSA \citep{vosa_08} to perform a Bayesian analysis on the spectral energy distribution of HD 180903 (See Appendix \ref{app:sed_fit} for detailed specifications), which returns $T_{\rm{eff}}=(7810 \pm 119)\,K,\log g=(2.9\pm0.2)\rm{dex},A_{\rm{V}}=0.44\pm0.05$, which favors the result of \citetalias{kinman_etal_00}. 

For stars that are observed by both works, we adopt the values measured by \citetalias{kinman_etal_00}. If both KPNO and CAT spectra are available for the same star, we use the [Fe/H] measured from KPNO spectra because of the higher signal-to-noise ratio and wider wavelength coverage. This will not introduce any systematic bias since the [Fe/H] discrepancies are all below 0.05 dex. For hot stars $(T_{\rm{eff}}>9000\,\rm{K})$ without direct [Fe/H] measurement, we adopt the values estimated from Mg II $\lambda$ 4481 line (column 11 of table 10 in K00), which is based on the assumption $\rm{[Mg/Fe]=0.43}$. If a star is observed by both \citetalias{kinman_etal_00} and \citetalias{behr_03_hs}, we prioritize using the measurement of the previous work. The only exception is HD 14829 because the quality of its spectra taken by \citetalias{kinman_etal_00} is too low for abundance analysis, so we use the value given by \citetalias{behr_03_hs} instead. We obtain the Gaia \texttt{source\_id} of each star from the SIMBAD database \citep{simbad_00} and cross-match it with the Gaia DR3 source catalog to obtain its color index $(BP-RP)$ . The adopted parameters of our nearby BHB sample are listed in Table \ref{tab:2}.

The BHB selection performed by \citetalias{kinman_etal_00} is of 100\% purity. BD+00 0145 is also discarded due to the large surface gravity, as mentioned by \citetalias{kinman_etal_00}. In \citetalias{behr_03_hs}, stars that are classified as ``HB'', ``Poss.HB" or ``RR Lyr?" are listed as potential BHB candidates. Those stars outside the $T_{\rm{eff}}$ range of [7000,11500]K are discarded. 

Additionally, we list two BHB candidates with $\rm{[Fe/H]>-1}$, which we discard for the following reasons: 

\begin{itemize}
  \item BD-07 0230: The values of $T_{\mathrm{eff}}$, $\log g$, $v\sin i$ and the location in the $\mathrm{(g-r)}_{0,\mathrm{SDSS}}-\mathrm{(i-z)}_{0,\mathrm{SDSS}}$ space are consistent with typical BHBs, but the error of $\log g$ is too large to make a definitive classification. Further investigation (e.g., visual inspection of Gaia RVS spectra, as will be discussed in Section \ref{subsec:rich}) is needed to examine its nature.
  \item HD 143459: The absolute magnitude is too bright to be a BHB, and the apparent magnitude is too close to the saturation limit of Gaia.
\end{itemize}

After removing the two stars above, 28 BHBs remain in the final HRS sample, which we name KB03. The precise parallax and reliable $\rm{[Fe/H]}$ measurement make it a valuable validation dataset to evaluate the performance of our calibration equations. To guide the absolute magnitude calibration in the following sections, we utilize the precise $T_{\rm{eff}}$ and $E(B-V)$ values given by \citetalias{kinman_etal_00} to fit the following standard BHB color-temperature relation:

\begin{equation}
     \log_{10}(T_{\rm{eff}}/8500K)=(0.88\pm0.08)x^2 \\
     -(0.44\pm0.01)x
     \label{eq:teff}
\end{equation}

\begin{figure}
    \centering
    \includegraphics[width=\linewidth]{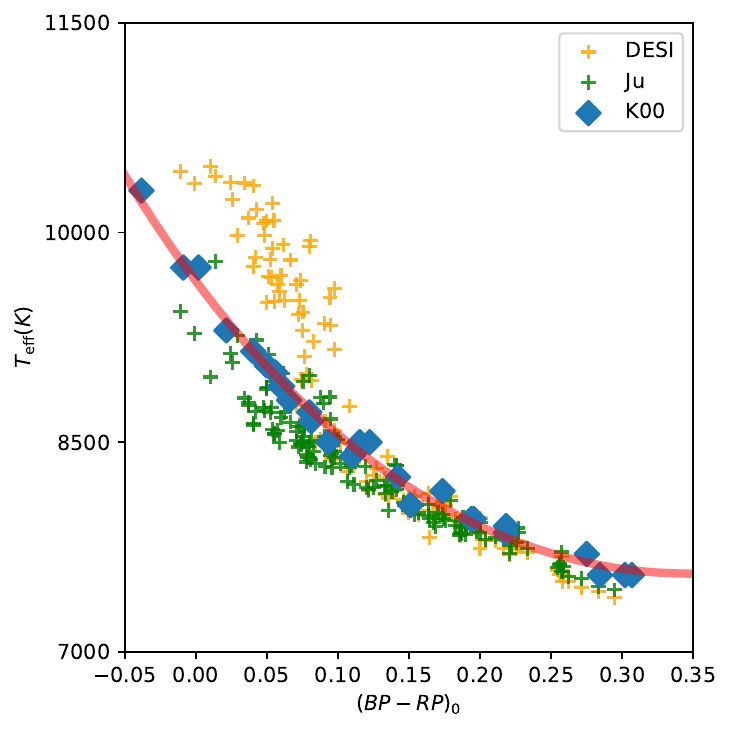}
    \caption{The relation between color index $(BP-RP)_0$ and effective temperature $T_{\rm{eff}}$ for BHB. Blue diamonds define the standard BHB sample from \citetalias{kinman_etal_00} and the red solid line shows the quadratic fit result. Orange and green crosses represent the $T_{\rm{eff}}$ measurements for the same BHB from DESI \citep{desi_dr1} and LAMOST \citep{ju_etal_25} spectra, respectively.}
    \label{fig:bprp_teff}
\end{figure}

Where $x=(BP-RP)_0-0.1$. The BHB luminosity at an intermediate effective temperature $T_{\rm{eff}}=8500\,K$ when $\rm{[Fe/H]=-1.6}$ defines the absolute magnitude zero-point in the next two subsections. To check the spectroscopic $T_{\rm{eff}}$ measurement in the DESI-LAMOST sample, we illustrate the correlation between $(BP-RP)_0$ \citep[extinction correction from][]{sfd_98} and $T_{\rm{eff}}$ in Figure \ref{fig:bprp_teff}. The color-temperature relation of \cite{ju_etal_25} more closely follows the trend delineated by Equation \ref{eq:teff} whereas \cite{desi_dr1} systematically overestimate $T_{\rm{eff}}$ when $(BP-RP)_0<0.1$. This lends further support for our choice of BHB parameter catalog.

\begin{deluxetable*}{cccccc}
\tablenum{2}
\tablecaption{Adopted Parameters of the KB03 sample with high-resolution spectroscopy\label{tab:2}}
\tablewidth{0pt}
\tablehead{
\colhead{Name} & \colhead{[Fe/H]\textsuperscript{a}} & \colhead{$E(B-V)$} & \colhead{(BP-RP)} & \colhead{$T_{\rm{eff}}(K)$} & \colhead{parallax(mas)}}
\decimalcolnumbers
\startdata
HD 2857 & -1.73 & 0.022 & 0.313 & 7550 & 1.40 \\
HD 4850 & -1.27 & 0.009 & 0.126 & 8450 & 1.68 \\
HD 8376 & -2.95 & 0.041 & 0.228 & 8150 & 1.57 \\
HD 13780 & -1.45 & 0.014 & 0.214 & 7950 & 1.43 \\
HD 14829 & -2.39 & 0.018 & 0.083 & 8900 & 1.19 \\
HD 31943 & -1.04 & 0.006 & 0.226 & 7900 & 3.37 \\
HD 252940 & -1.77 & 0.048 & 0.371 & 7550 & 2.24 \\
HD 60778 & -1.49 & 0.028 & 0.188 & 8050 & 2.13 \\
HD 74721 & -1.42 & 0.012 & 0.077 & 8900 & 2.66 \\
HD 78913 & -1.43 & 0.034 & 0.160 & 8500 & 2.22 \\
HD 86986 & -1.81 & 0.022 & 0.223 & 7950 & 3.64 \\
HD 87047 & -2.47 & 0.006 & 0.226 & 7850 & 1.44 \\
HD 87112 & -1.46 & 0.003 & -0.005 & 9750 & 1.84 \\
HD 93329 & -1.32 & 0.014 & 0.161 & 8250 & 2.30 \\
HD 106304 & -1.34 & 0.038 & 0.052 & 9750 & 2.66 \\
BD +42 2309 & -1.63 & 0.013 & 0.083 & 8800 & 1.02 \\
HD 109995 & -1.72 & 0.022 & 0.122 & 8500 & 4.23 \\
BD +25 2602 & -1.98 & 0.008 & 0.121 & 8400 & 1.34 \\
HD 117880 & -1.64 & 0.077 & 0.124 & 9300 & 2.70 \\
HD 128801 & -1.45 & 0.01 & -0.025 & 10300 & 3.15 \\
HD 130095 & -1.87 & 0.072 & 0.151 & 9000 & 3.80 \\
HD 130201 & -1.00 & 0.035 & 0.128 & 8650 & 1.69 \\
HD 139961 & -1.71 & 0.051 & 0.190 & 8500 & 2.73 \\
HD 161817 & -1.55 & 0.000 & 0.302 & 7550 & 5.25 \\
HD 167105 & -1.56 & 0.024 & 0.082 & 9050 & 2.46 \\
HD 180903 & -1.43 & 0.098 & 0.405 & 7700 & 1.89 \\
HD 213468 & -1.67 & 0.008 & 0.051 & 9150 & 1.05 \\
BD +01 0548 & -2.19 & 0.046 & 0.141 & 8714 & 1.22 \\
\enddata
\tablecomments{This table combines the information provided by \citetalias{kinman_etal_00} and \citetalias{behr_03_hs}. The solar abundance of iron relative to the number of atoms is -4.54 \citep{grevesse_etal_96}.  \textsuperscript{a}: Mainly comes from \citetalias{kinman_etal_00}.}
\end{deluxetable*} 

\section{Results} \label{sec:resu}

\subsection{GC-based Calibration}

To fully capture the dependence of BHB luminosity on $(BP-RP)$  and [Fe/H], we perform a least-squares fit on the GC BHB sample (defined in Section \ref{subsec:gc_bhb}) with a second-order polynomial as a function of $(BP-RP)$, and an additional linear correction term in [Fe/H]. The calibration equation is defined as follows:

\begin{equation}
    M_{\rm{G}}(x,y)= a_2\cdot x^2+a_1\cdot x+b\cdot y+c
    \label{eq:1}
\end{equation}

where $x=(BP-RP)_0 -0.1,y=\rm{[Fe/H]}+1.6$. The parameter $b$ quantifies the slope of $M_{\rm{G}}$ variation with $\rm{[Fe/H]}$. The zero-point parameter $c$ has the physical meaning of the absolute magnitude of a hypothetical BHB with $T_{\rm{eff}}=8500\,K$ and $\rm{[Fe/H]=-1.6}$. The color index is normalized at $(BP-RP)_0=0.1$ to match $T_{\rm{eff}}=8500 K$, according to the BHB standard color-temperature relation defined by Equation \ref{eq:teff}.

\begin{figure*}[ht]
    \centering
    \includegraphics[width=\textwidth]{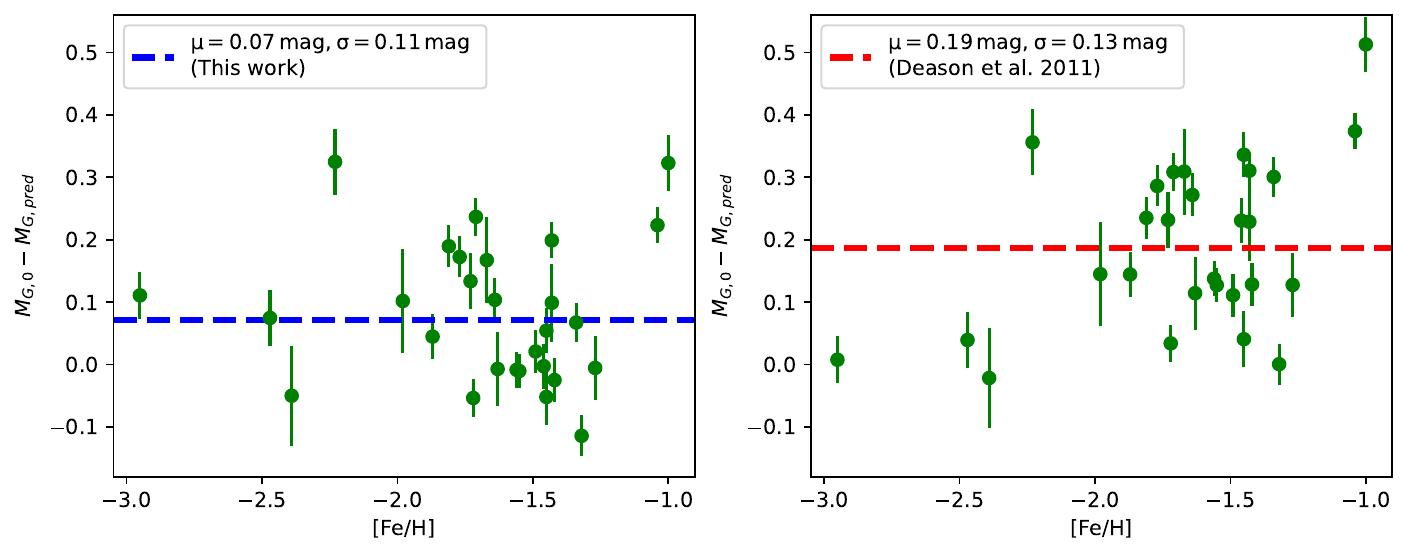}
    \caption{The difference between actual and predicted Gaia $ G$- band absolute magnitude of the KB03 BHB sample. Equation \ref{eq:eq_gc} and Equation 1 of \cite{cetus_bhb_22} \citep[adapted from Equation 7 of][]{deason_etal_11} are applied in the left and right panels, respectively.}
    \label{fig:kb03_bhb}
\end{figure*}

The best-fit parameters are: $a_2=6.19\pm 0.27,a_1=-2.14\pm 0.03,b=0.13\pm 0.01,c=0.72\pm 0.01$. The residual standard deviation is 0.08 mag. Both b and c are consistent with the constraints given in Equation \ref{eq:mg_gc}. To investigate the performance of the best-fit equation, we use it to predict the absolute magnitude of the KB03 sample and compare it against the parallax-based value. The difference between the observed and predicted values of $M_G$ is plotted against $\rm{[Fe/H]}$ in the left panel of Figure \ref{fig:kb03_bhb}. For comparison, we applied the equation 1 of \cite{cetus_bhb_22} \citep[transformed from the equation 7 derived by][]{deason_etal_11} and display the same quantity in the right panel of the same Figure. The statistical error of the observed $M_G$ is evaluated as $\sigma_{M_G}=\sqrt{(2\times \sigma_{\varpi}/\varpi)^2+(R_G\times \sigma_{E(B-V)})^2}$. We assume the statistical error of extinction is 0.012, matching the standard deviation between the extinction values reported by \citetalias{kinman_etal_00} and \cite{sfd_98} for BHBs with $|b|>20^{\circ}$. Without including the $\rm{[Fe/H]}$ term, the median of residuals exhibit increasing trend with $\rm{[Fe/H]}$, providing empirical evidence for the metallicity dependence of BHB luminosity. After introducing the additional metallicity slope term, the median of the residuals is reduced from 0.19 to 0.07 mag, and the scatter is reduced from 0.13 mag to 0.11 mag. This demonstrates that our formula improves the systematic and statistical errors of the previous calibration by 6\% and 1\%, respectively. The improvement in statistical error is not significant because the KB03 sample is concentrated around $\rm{[Fe/H]=-1.6}$ dex, consistent with the findings of previous works \citep{utkin_dambis_20,barbosa_etal_22,ju_etal_26}. 

\subsection{Field BHB Calibration} 

Instead of directly using absolute magnitude, we adopted astrometric-based luminosity $\varpi 10^{0.2\times m_G-2}(=10^{0.2M_G})$ \citep{feast_97,arenou_luri_99} as the fitted quantity in the field BHB calibration. This approach avoids biases caused by non-linear conversion from parallax to absolute magnitude \citep{lutz_kelker_73} and allows the use of low-quality parallax measurements. To avoid the Lutz-Kelker bias and make full use of high-quality spectra, we do not impose any cut on the relative parallax error in the sample selection like \cite{ju_etal_26}. To facilitate direct comparison with the absolute magnitude zero-point of the globular cluster calibration, we define a normalized version of the absolute magnitude as follows:
\begin{equation}
 M_{\rm{G}}=a\log_{10}{(T_{\rm{eff}}/8500\,\rm{K})}+b(\rm{[Fe/H]}+1.6)+c
 \label{eq:4}
\end{equation}
Where parameter $a$ quantifies the slope of $M_{\rm{G}}$ variation with $T_{\rm{eff}}$. The other two parameters share the same physical meaning as in the previous section to facilitate a direct comparison of the metallicity slope term and the absolute magnitude zero-point.

In the least-squares fitting of Equation \ref{eq:4}, we treat the random error of parallax as the main source of uncertainty and the extinction error as a negligible effect.  For extinction correction, we first utilize spectroscopic $T_{\rm{eff}}$ to derive $(BP-RP)_0$ based on Equation \ref{eq:teff}. The G-band extinction is then evaluated as $A_G=[(BP-RP)_{\rm{obs}}-(BP-RP)_0]R_G/(R_{BP}-R_{RP})$. The Gaia passbands extinction coefficients $(R_G=2.516,R_{G_{BP}}=3.266,R_{G_{RP}}=1.936)$ come from table 1 of \cite{huang_etal_21}. We correct the parallax zero-point bias using the formula from the \texttt{gaiadr3\_zeropoint} package \footnote{\url{https://gitlab.com/icc-ub/public/gaiadr3\_zeropoint}} \citep{lindegren_zp_21}. The parallax uncertainty is inflated using equation 16 of \cite{el_badry_21}. The best-fit parameter set is: $a=4.54\pm 0.37,b=0.14\pm 0.02,c=0.72\pm 0.01$. Both the metallicity slope term $b$ and the absolute magnitude zero-point $c$ exhibit reasonable agreement with the ones derived in the globular cluster calibration.

As an external check, we perform the same fitting with the KB03 standard sample and obtain the following result: $a=4.19\pm 0.52,b=0.15\pm 0.06,c=0.79\pm 0.02$. Both slope terms exhibit reasonable agreement within error bars. The metallicity slope term exhibits a 2.5$\sigma$ deviation from the zero value, which is less significant than the results obtained on the other two samples due to the smaller sample size but still favors the existence of $M_{\rm{G}}$ dependence on $\rm{[Fe/H]}$.  Since the absolute magnitude zero-point set by the KB03 sample is less precise than the two previous calibrations, the relatively large discrepancy (0.07 mag) does not necessarily invalidate the previous results but implies a potential systematic bias in distance estimates at the 3.5\% level or effect of small-number statistic.

To summarize, we list the two calibration equations as follows:
\begin{equation}
     M_{\rm{G}}= 6.19\cdot x^2-2.14\cdot x+0.13\cdot(\rm{[Fe/H]+1.6})+0.72 
     \label{eq:eq_gc}
\end{equation}

Where $x=(BP-RP)_0-0.1$.
\begin{equation}
    M_{\rm{G}}=4.54\log_{10}{(T_{\rm{eff}}/8500\,\rm{K})}+0.14(\rm{[Fe/H]}+1.6)+0.72
    \label{eq:eq_field}
\end{equation}

Since the $T_{\rm{eff}}$ scale calibration varies across different spectroscopic surveys, Equation \ref{eq:eq_field} is not recommended unless the adopted spectroscopic $T_{\rm{eff}}$ measurement conforms to the standard $(BP-RP)_0-T_{\rm{eff}}$ relation set by Equation \ref{eq:teff}. To calculate the absolute magnitude of BHB in other optical passbands, readers are advised to cross-match our GC BHB (or LAMOST field BHB) sample against the BEst STar database \citep{best_26} to obtain well-calibrated synthetic magnitudes for their preferred filters and redo the above calibration.

\section{Discussion} \label{sec:discu}
\subsection{Comparison with Previous Works} \label{subsec:comp}
\cite{deason_etal_11} analyzed 10 globular clusters with SDSS photometry, 8 of which are also used in our work, but did not detect a dependence of the BHB absolute magnitude on $\rm{[Fe/H]}$. This non-detection is understandable given the relatively weak metallicity dependence of BHB luminosity predicted by our calibration. Within the metallicity interval spanned by their clusters ($-2.3 < \mathrm{[Fe/H]} < -1.3$), our equation predicts a variation of 0.13-0.14 mag in the absolute magnitude scale, comparable to the intrinsic spread ($\sim$ 0.1 mag) of the BHB color-absolute magnitude sequence in SDSS. Such a modest variation would therefore be difficult to distinguish from the intrinsic scatter. In addition, ground-based SDSS photometry of crowded GC fields is generally subject to larger photometric uncertainties, which broaden the BHB color–magnitude sequence and  dilutes the metallicity-dependent signal. Furthermore, the uncertainties in GC distance measurements were also larger in the pre-Gaia era, adding additional challenge to the detection of this effect.

\cite{hu_etal_25} calibrated GC BHBs in the synthetic SkyMapper passbands using a first-order polynomial. Due to its linear form, their equation results in a systematic deviation at the blue end of the BHB sequence. They also include several clusters located in the region of high extinction ($E(B-V)>0.1$), where the distance uncertainty is larger. Among the 13 clusters common to both studies, our selection strategy identifies more BHB stars in every cluster. This suggests that the use of synthetic griz photometry (in the SDSS passbands) can achieve higher sample completeness, thereby better preserving the morphology of the BHB color–magnitude sequence. Despite adopting the same sets of extinction and distance values as in our work, the equation of \cite{hu_etal_25} predicts a metallicity slope term of $\rm{0.23\,mag\,dex^{-1}}$, nearly twice that predicted by our calibration. When we rederive Equation \ref{eq:1} with the 13 common clusters, we obtain a metallicity coefficient of $c=0.10\pm0.01$, which remains significantly smaller than the value reported by \cite{hu_etal_25}. This suggests that the inclusion of the nine low-latitude clusters in their sample may be responsible for the discrepancy.

\begin{figure}
    \centering
    \includegraphics[width=\linewidth]{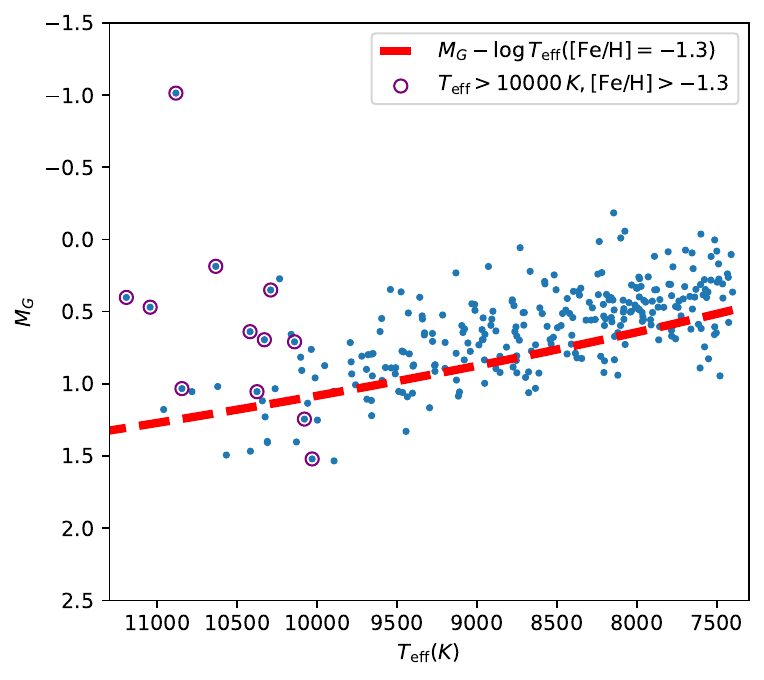}
    \caption{Blue solid points depict the distribution of LAMOST field BHBs (defined in Section \ref{subsec:abl})in the $M_G-T_{\rm{eff}}$ after applying a relative parallax error cut $\varpi/\sigma_{\varpi}>15$ and canceling the $T_{\rm{eff}}<10^4K$ restraint. BHBs with $T_{\rm{eff}}>10^4 K\,\&\,\rm{[Fe/H]>-1.3}$ are marked by empty purple circles. The red dashed line delineates the $M_G$ prediction from Equation \ref{eq:eq_field} for BHBs with $\rm{[Fe/H]=-1.3}$.  }
    \label{fig:rich_test}
\end{figure}

\cite{ju_etal_26} revealed a much weaker metallicity slope term ($\rm{0.053\, mag\,dex^{-1}}$) in their absolute magnitude calibration, despite the more stringent cut in the Gaia parallax error. We found that their fit is significantly biased by a small group of BHB candidates with $T_{\rm{eff}}>10^4 K\,\&\,\rm{[Fe/H]>-1.3}$. For testing purpose, we temporarily relief the $T_{\rm{eff}}$ restraint in the field BHB selection of Section \ref{subsec:abl} and plot their distribution in the $M_G-T_{\rm{eff}}$ space for those with $\varpi/\sigma_{\varpi}>15$ in Figure \ref{fig:rich_test}. Although they are more metal-rich than other BHBs within the same $T_{\rm{eff}}$ range, their Gaia G band luminosity is higher than the theoretical prediction of Equation \ref{eq:eq_field} when $\rm{[Fe/H]=-1.3}$. The best-fit result after canceling the $T_{\rm{eff}}<10^4K$ restraint is $a=2.07\pm 0.32,b=0.02\pm0.03,c=0.68\pm 0.01$. The temperature slope term is inconsistent with the values obtained from the KB03 sample. The significance of metallicity dependence is reduced to being consistent with zero, and the absolute magnitude zero-point exhibits a larger discrepancy from the globular cluster calibration. We therefore remove these stars from the field BHB calibration to ensure consistency between the two calibrations.

\subsection{Limitation and Caveats}
By definition, parallax bias correction correlates with the absolute magnitude zero-point in the astrometric based luminosity fitting. We used the formula derived by \cite{lindegren_zp_21} to correct the zero-point bias of Gaia DR3 parallaxes. However, for 32 \% of the field BHB sample, their effective wavenumber $\nu_{\mathrm{eff}}$ \citep[a parameter that encodes color information of the Gaia source, check section 2.2 of ][for its definition]{lindegren_zp_21} is outside the applicable range of the formula, and the corresponding parallax correction is evaluated by extrapolation. More robust determination of Gaia parallax bias is needed to reduce the systematic bias of the absolute magnitude zero-point.

Despite the good consistency between the two calibration equations (Equations \ref{eq:eq_gc} and \ref{eq:eq_field}), the precision of photometric distance determination given by our equation is limited by the quality of the atmospheric parameter measurement, particularly $\rm{[Fe/H]}$. Firstly, the precision of the iron abundance in the field BHB sample is not robustly calibrated. Further investigation using high-resolution spectra is required. Secondly, the measurements of effective temperature, extinction, and iron abundance are correlated with each other, which becomes more and more challenging at higher $T_{\rm{eff}}$. As can be seen in Figure \ref{fig:ju_desi}, DESI measurements on BHB give a systematically higher $T_{\rm{eff}}$ than \cite{ju_etal_24} beyond 9000 K, and the standard deviation of the [Fe/H] difference is as large as 0.4 dex, irrespective of the data selection criteria. This suggests that further cross-checking of the existing spectra-processing pipelines is required to achieve better cross-survey agreement, which is crucial for homogeneous distance determination and beyond the scope of this work.

\subsection{Possible Metal-Rich BHBs} \label{subsec:rich}

$\rm{[Fe/H]=-1}$ is often considered the metal-rich edge of the BHB metallicity distribution, and our calibration is accordingly restricted to $\rm{[Fe/H]\leq -1}$, the range spanned by the high-latitude globular clusters. However, several lines of evidence suggest the existence of BHBs with $\rm{[Fe/H]> -1}$. Such metal-rich BHB populations have been identified in the globular clusters NGC 6388 ($\rm{[Fe/H]=-0.55}$) and NGC 6441 ($\rm{[Fe/H]=-0.46}$) \citep{rich_etal_97}, possibly due to helium enrichment \citep{moehler_06,busso_etal_07,yoon_etal_08}. BHB candidates of solar metallicity are also found in the Galactic bulge region \citep{peterson_etal_01}. Unfortunately, the reddenings of these systems are too large for precise absolute magnitude calibration. In the solar neighborhood, the search is further complicated by the fact that potential metal-rich BHBs are significantly outnumbered by BS contaminants. Medium-resolution Gaia RVS spectra (R $\sim$ 11,500) \citep[available for stars brighter than $G_{RVS}\simeq 16$][]{gdr4_rvs} offers a way forward. A practical method to select BHBs from RVS spectra would yield a list of nearby BHB candidates, possibly including metal-rich ones, that are worthy of high-resolution spectroscopic follow-up. Investigating the existence of metal-rich BHBs would also improve our understanding of how BHBs should be defined as a stellar class. We propose such a selection method in the remainder of this section.

\begin{figure*}[ht]
    \centering
    \includegraphics[scale=0.65]{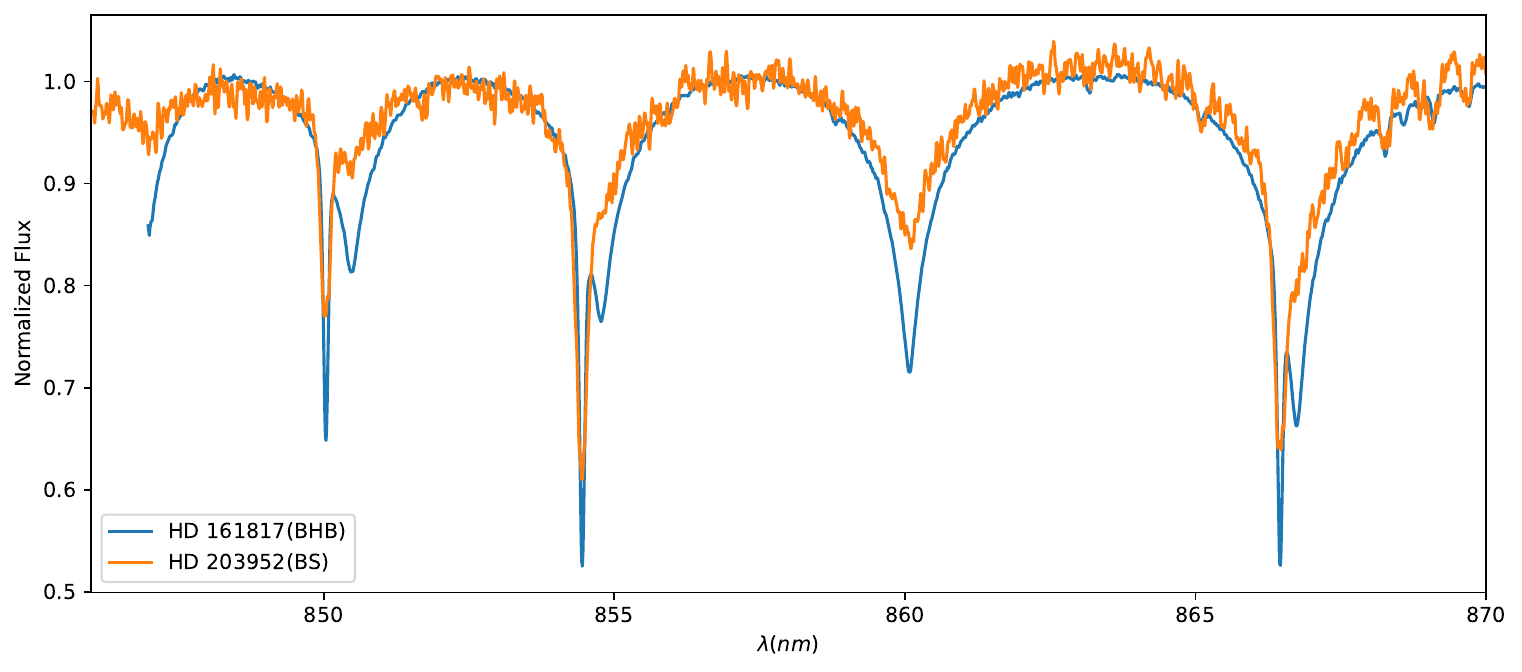}
    \caption{Mean Gaia RVS spectra of the typical BHB HD 161817 (blue) and the BS candidate HD 203952 (orange), which have similar \texttt{vbroad} and $\rm{(g-r)_{0,SDSS}}$. The BHB shows stronger double-dip features in the Ca II triplet–Paschen blended regions and a deeper unblended Paschen line.}
    \label{fig:rvs_spec}
    
\end{figure*}

Besides surface gravity, a rigorous BHB/BS  classification requires consideration of the projected rotational velocity $v\sin i$ \citep[smaller than 30 $\mathrm{km\,s^{-1}}$ for true BHB according to][]{peterson_83}, a quantity that is challenging to measure in low-resolution spectra (e.g., LAMOST). In this context, the Gaia RVS spectra offer significant diagnostic value. The shape of the hydrogen Paschen lines serves as a surface gravity indicator, and the degree of blending between the Calcium triplet and Paschen lines provides a sensitive probe of rotation: in genuine BHBs, the Paschen lines are narrow and sharp, whereas high-$v\sin i$ contaminants such as BSs exhibit broader, more blended profiles. Since BHBs occupy a narrow locus in the Kiel diagram, their surface gravity and hence Paschen line profile are effectively determined by $T_{\rm{eff}}$ alone. The RVS spectra of the KB03 sample can therefore serve as a standard against which RVS spectra of BHB candidates can be compared visually within discrete effective temperature bins to assess membership. To visualize the effect of varying ${\rm{log}}\,g$ with projected rotational velocity and effective temperature kept fixed, we compare the Gaia RVS spectra of a BS candidate HD 203952 against the typical BHB HD 161817. These two stars have similar values of \texttt{vbroad} (a form of projected rotational velocity given by the Gaia DR3 source catalog) and $\rm{(g-r)_{0,SDSS}}$ (implying similar $T_{\rm{eff}}$) and are located at the red end of the BS and BHB sequences in the $\mathrm{(g-r)_{0,SDSS}-(i-z)_{0,SDSS}}$ color space, respectively. As illustrated in Figure \ref{fig:rvs_spec}, within the three wavelength intervals where the Calcium triplet and Paschen lines are blended, the BHB star exhibits stronger double-dip features than the BS star. The only Paschen line free of blending can also reach greater depth for BHB stars. We compare the Gaia RVS spectra of BHB/BS pairs at other $T_{\rm{eff}}$ values and find similar trends, confirming that the Paschen line profile has constraining power on surface gravity despite the blending from the Calcium triplet, which is consistent with the findings of \cite{gdr4_ap}.

\begin{figure*}[ht]
    \centering
    \includegraphics[scale=0.65]{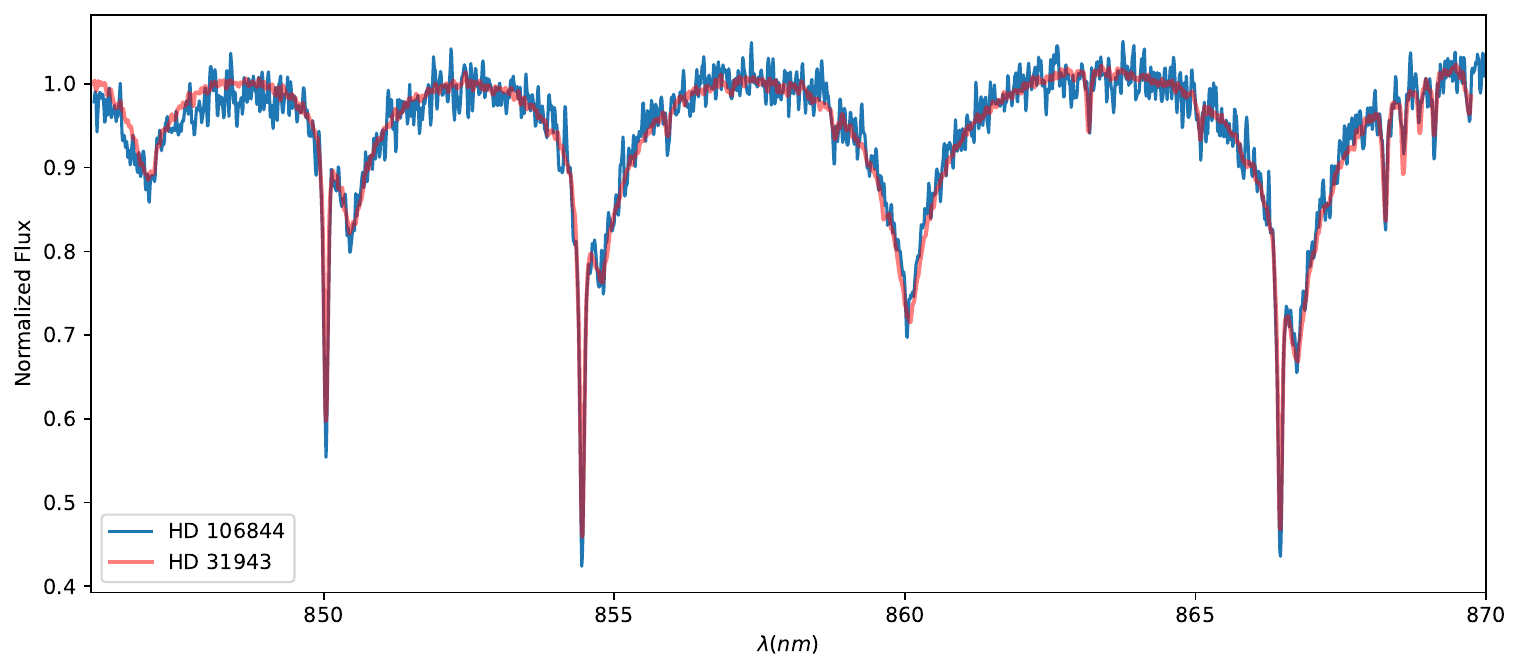}
    \caption{Mean Gaia RVS spectra of the metal-rich BHB candidate HD\,106844 (blue) and the reference BHB HD\,31943 (\([\mathrm{Fe/H}] = -1.04\); light red). The Ca\,II triplet lines are sharp and stronger in HD\,106844 than in HD\,31943, suggesting a higher \([\mathrm{Fe/H}]\).}
    \label{fig:rvs_bhb}
\end{figure*}

Following the methodology described above,  we present a possibly metal-rich BHB candidate with disk-like kinematics, HD~106844, identified using the method described above. The star was drawn from the photometric BHB sample of \citet{hu_etal_25}, and a Bayesian SED fit using VOSA returns $T_{\rm{eff}}=(7628\pm213)\, K,{\rm{log}}\,g=(3.1\pm 0.2) \,{\rm{dex}}, A_{\rm{V}}=0.10\pm 0.08$, consistent with the atmospheric properties of a typical BHB. Its spectral morphology closely resembles that of HD 31943 ($[\rm{Fe/H}] = -1.04$). As shown in Figure \ref{fig:rvs_bhb}, the Calcium triplet lines are sharp, as expected for slowly rotating stars with lower surface gravity, yet reach greater depth, indicative of a $[\rm{Fe/H}]$ value in excess of that of HD~31943. Orbit integration in \texttt{MWPotential2014} \citep{bovy_15} yields an eccentricity of 0.13 and a maximum vertical height of 0.57 kpc, both characteristic of thin disk kinematics. This aligns with the stellar evolution model of \cite{bobrick_etal_24}, which proposed that metal-rich BHBs can form through binary mass transfer for thin disc stars younger than 10 Gyr. Since consensus on the BHB binary fraction has not been reached \citep{belokurov_etal_20,guo_etal_25,culpan_etal_25}, more work is needed to verify this mechanism. Future Gaia DR4 will likely reveal more BHB candidates with similar chem-dynamical properties as more RVS mean spectra become available. Dedicated follow-up with high-resolution spectroscopy is needed to verify their nature and refine the atmospheric parameter measurements to facilitate future absolute magnitude calibration within a wider $\rm{[Fe/H]}$ range.

\section{Conclusion} \label{sec:conclu}

In this work, we derive a new empirical calibration of the absolute \textit{Gaia} $G$ band magnitude of BHB stars that explicitly accounts for the dependence on both color index $(BP-RP)$ (or effective temperature $T_{\rm{eff}}$) and iron abundance $[\rm{Fe/H}]$. Using BHB sequences in high-latitude globular clusters, we fit a second-order polynomial in color with a linear metallicity correction term. The absolute magnitude zero-point defined by BHB with $T_{\rm{eff}}=8500K,\rm{[Fe/H]=-1.6}$ is constrained at 0.72 mag with 1\% precision and independently verified by an astrometry-based luminosity fit to a field BHB sample drawn from LAMOST DR5, cross-matched with DESI DR1 for metallicity calibration. The two distance scales agree within a systematic difference below 2\%, providing strong evidence for the internal consistency of our approach. Both calibration equations predict a systematic variation of 0.13-0.14 mag in Gaia G band absolute magnitude per 1 dex of [Fe/H]. Cross-validation with the high-resolution spectroscopic BHB sample (KB03) demonstrates that the residual metallicity-related bias is alleviated compared to the previous calibration.

We further caution that our calibration is currently restricted to $[\rm{Fe/H}] \leq -1$, and a systematic search for metal-rich BHB ($\rm{[Fe/H]>-1}$) is essential to extend our calibration to a wider $\rm{[Fe/H]}$ range. We propose visual inspection of the Paschen line profile in the Gaia RVS spectra as a promising method of BHB identification in the solar neighborhood and present a possible metal-rich BHB candidate via this method.

Taken together, our results represent a significant step toward establishing BHB stars as robust distance indicators. Future improvements will benefit from high-resolution spectroscopic follow-up studies and refinement of [Fe/H] measurement in low-resolution spectra.

\acknowledgments
CC thanks Sergey Koposov, Maosheng Xiang, Ting Li, Bowen Huang, Jie Ju, and Wenyuan Cui for their useful advice.

This work is supported by the National Natural Science Foundation of China under grant Nos. 12233001, 12533004, by the National Key R\&D Program of China under grant No. 2024YFA1611602, by a Shanghai Natural Science Research Grant (24ZR1491200), by the ``111'' project
of the Ministry of Education under grant No. B20019, and by the China Manned Space Program with grant Nos. CMS-CSST-2025-A08, CMS-CSST-2025-A09 and CMS-CSST-2025-A11, and in part by Office of Science and Technology, Shanghai Municipal Government (grant Nos. 24DX1400100, ZJ2023-ZD-001). This work made use of the Gravity Supercomputer at the Department of Astronomy, Shanghai Jiao Tong University. Y.H. acknowledges support from the National Key R\&D Programme of China (grant Nos. 2025YFF0510603) and the National Science Foundation of China (NSFC grant No. 12422303). X.-X.X. acknowledges support from the National Key Research and Development Program of China No. 2024YFA1611902, National Natural Science Foundation of China (NSFC) under grants No. 12588202 and 12633005, CAS Project for Young Scientists in Basic Research grant No. YSBR-062, the Strategic Priority Research Program of Chinese Academy of Sciences grant No. XDB1160102, and the science research grants from the China Manned Space Project with NO. CMS-CSST-2025-A11, and the National Astronomical Observatories Chinese Academy of Sciences Nos. E5ZB0301, E4ZB0301, E6510301 and E6510302.

This work has made use of data from the European Space Agency (ESA) mission {\it Gaia} (\url{https://www.cosmos.esa.int/gaia}), processed by the {\it Gaia} Data Processing and Analysis Consortium (DPAC, \url{https://www.cosmos.esa.int/web/gaia/dpac/consortium}). Funding for the DPAC has been provided by national institutions, in particular the institutions participating in the {\it Gaia} Multilateral Agreement.

This publication makes use of VOSA, developed under the Spanish Virtual Observatory (https://svo.cab.inta-csic.es) project funded by MCIN/AEI/10.13039/501100011033/ through grant PID2020-112949GB-I00.
VOSA has been partially updated by using funding from the European Union's Horizon 2020 Research and Innovation Programme, under Grant Agreement nº 776403 (EXOPLANETS-A). This research has made use of the SIMBAD database, CDS, Strasbourg Astronomical Observatory, France.

Guoshoujing Telescope (the Large Sky Area Multi-Object Fiber Spectroscopic Telescope, ``LAMOST'') is a National Major Scientific Project built by the Chinese Academy of Sciences. Funding for the project has been provided by the National Development and Reform Commission. LAMOST is operated and managed by the National Astronomical Observatories, Chinese Academy of Sciences.

This research used data obtained with the Dark Energy Spectroscopic Instrument (DESI). DESI construction and operations is managed by the Lawrence Berkeley National Laboratory. This material is based upon work supported by the U.S. Department of Energy, Office of Science, Office of High-Energy Physics, under Contract No. DE–AC02–05CH11231, and by the National Energy Research Scientific Computing Center, a DOE Office of Science User Facility under the same contract. Additional support for DESI was provided by the U.S. National Science Foundation (NSF), Division of Astronomical Sciences under Contract No. AST-0950945 to the NSF’s National Optical-Infrared Astronomy Research Laboratory; the Science and Technology Facilities Council of the United Kingdom; the Gordon and Betty Moore Foundation; the Heising-Simons Foundation; the French Alternative Energies and Atomic Energy Commission (CEA); the National Council of Humanities, Science and Technology of Mexico (CONAHCYT); the Ministry of Science and Innovation of Spain (MICINN), and by the DESI Member Institutions: www.desi.lbl.gov/collaborating-institutions. The DESI collaboration is honored to be permitted to conduct scientific research on I’oligam Du’ag (Kitt Peak), a mountain with particular significance to the Tohono O’odham Nation. Any opinions, findings, and conclusions or recommendations expressed in this material are those of the author(s) and do not necessarily reflect the views of the U.S. National Science Foundation, the U.S. Department of Energy, or any of the listed funding agencies.

%

\vspace{5mm}
\facilities{Gaia, LAMOST, DESI}


\software{astropy \citep{astropy_22}, matplotlib \citep{hunter_07}, scipy \citep{scipy},  topcat \citep{taylor_05}, dustmaps \citep{dustmaps_18}, VOSA \citep{vosa_08}}


\vspace{18mm}
\appendix
\section{Specifications of the SED Fitting}
\label{app:sed_fit}
We use Gaia XP synthetic photometry in J-PAS and SDSS systems to constrain the effective temperature $T_{\rm{eff}}$, surface gravity $\log g$, and V-band extinction $A_V$ of the BHB candidates on the VOSA website \citep{vosa_08}. Since metallicity is difficult to constrain in Gaia XP spectra of hot stars, we keep it fixed at $\rm{-1.5}$, a typical value for BHB. The default extinction law of the VOSA site is from \cite{fitzpatrick_99} with improvements made by \cite{indebetouw_etal_05} in the infrared. We choose $R_V=3.1$ and allow the $A_{\rm{V}}$ to vary between 0 and 0.6. This configuration is adequate for the BHB considered in this paper since their $E(B-V)$ values never exceed 0.2. The $\alpha(=0.4)$ enhanced version of ATLAS9 Kurucz ODFNEW/NOVER models \citep{atlas9_03} are adopted. Fitting results are retrieved from the ``Model Bayes Analysis" mode. In the case of HD 180903, we add the synthetic GALEX FUV magnitude from IUE spectra \citep{galex_synphot_16} to reduce the degeneracy between $T_{\rm{eff}}$ and $A_V$ and tighten the $T_{\rm{eff}}$ constraint.

\bibliography{sample63}{}
\bibliographystyle{aasjournal}


\end{document}